# Predictive Thermal Management for Liquid-Cooled BESS via Data-Driven Modeling and EMS Integration

Bing Li, Ding Wang*, Ke Wang
Midea Corporate Research Center
Midea Group
Foshan, China
{libing134,ding2.wang, wangke138}@midea.com
*Corresponding Author

***Abstract*— Battery Energy Storage Systems (BESS) require effective thermal management to ensure performance, safety, and longevity. This paper presents a practical AI-based thermal management framework that combines Energy Management System (EMS)-based battery thermal load prediction with data-driven modeling of the cooling system. An AI model of the Liquid Cooling Unit (LCU) is developed to characterize its cooling capacity and power consumption under different operating states, environmental conditions, and control set-points. A supervisory control strategy, aware of battery State-of-Health (SOH), optimizes the cooling unit’s operating modes and temperature set-points to minimize energy consumption and battery degradation. The framework features a high-level controller that uses the EMS dispatch plan to anticipate heat generation and proactively adjust LCU operation. The proposed approach aims to maintain battery temperature within the optimal range while reducing cooling power usage and slowing battery aging. Experimental results from a 5.11 MWh liquid-cooled BESS show up to 25% cooling energy reduction and 3 °C lower battery temperature compared with threshold-based control.**

## I. Introduction

Large-scale lithium-ion BESS installations are increasingly prevalent for applications like peak shaving, renewable integration, and grid services. Maintaining batteries within a safe temperature range is critical, as temperature directly impacts performance, safety, and degradation. Studies have shown that even a 1 °C increase in battery temperature (within 30–40 °C) can shorten lifespan by on the order of months. Conversely, excessively low temperatures can hinder performance [1]. Thus, thermal management systems (TMS) are essential for optimal BESS operation, although historically TMS development has lagged behind the more extensively studied EMS in importance [2]. In modern containerized BESS, advanced cooling methods (e.g. liquid cooling) are employed to handle high thermal loads efficiently, but improper control can lead to unnecessary energy consumption or thermal stress.

Conventional BESS thermal management approaches often rely on feedback control to maintain temperature. For example, PID regulators and rule-based (fuzzy) controllers have been used to stabilize battery temperatures in electric and hybrid vehicles. While such methods can be effective in keeping temperatures in check, they may result in higher auxiliary energy usage (e.g. increased fan or pump power) and do not explicitly consider long-term battery aging or operational cost [1][2]. Advanced control techniques like Model Predictive Control (MPC) have shown promise in optimizing battery thermal management. An MPC-based cooling strategy can reduce coolant usage and temperature non-uniformity compared to PID control [3]. Prior studies in the electric vehicle domain demonstrated that MPC achieves tighter thermal regulation with lower energy consumption, albeit with higher computational effort. These MPC strategies, developed largely for electric vehicles, can be adapted to stationary BESS thermal control. Notably, an MPC strategy for EV battery cooling that explicitly considered energy savings and battery lifespan was reported by Xie *et al.* (2020) [3], indicating the feasibility of health-aware thermal control. However, *adaptive cooling control* in the context of stationary BESS has received comparatively little attention in literature. Traditional TMS in stationary systems often operate with fixed set-points or reactive control, lacking integration with the BESS’s energy operation strategy or battery health considerations.

At the same time, recent research in BESS operation has highlighted the importance of incorporating battery degradation into control and dispatch decisions. Aging-aware operational strategies can significantly improve the life-cycle profitability of BESS [4]. For instance, optimizing BESS use with an added penalty for battery degradation was shown to markedly increase lifetime returns compared to naive strategies. Furthermore, integrating thermal management with power control can slow down battery health degradation. A recent study on multi-module BESS demonstrated that a coordinated control maintaining more uniform and lower battery temperatures resulted in reduced SOH loss, whereas a conventional rule-based approach led to higher peak temperatures and accelerated aging [5]. These findings underscore the value of SOH-aware control, where thermal management is not only about immediate temperature control but also about preserving long-term battery health.

This paper addresses the above gaps by proposing an integrated thermal management framework for BESS, which proactively manages cooling based on predicted battery thermal load and explicitly accounts for battery SOH. The key features of the proposed framework include:

- **EMS-informed thermal load prediction:** Utilizing the EMS’s planned charge/discharge schedule to forecast the battery’s heat generation ahead of time, enabling proactive thermal control.

- **Data-driven cooling system modeling:** Developing an empirical model of the cooling unit (LCU) capacity and power consumption in various modes, rather than relying solely on theoretical HVAC models. This model captures the cooling system’s performance characteristics and efficiency.

- **SOH-aware optimization logic:** Formulating a supervisory control algorithm that decides optimal LCU operating modes and temperature set-points by minimizing a cost function that balances cooling energy use against battery degradation penalties. The controller strives to keep battery temperature in an optimal range for longevity [3][4].

- **Supervisory control architecture:** Implementing a hierarchical control structure that interfaces with the BESS EMS, Battery Management System (BMS), and the cooling unit. The high-level controller issues mode commands and set-points to the LCU (e.g. turning on/off cooling or adjusting thermostat settings) based on predictive optimization, while lower-level controllers ensure those set-points are met.

By combining these elements, the framework aims to maintain optimal thermal conditions with minimal energy expenditure and reduced impact on battery health. The following sections describe the design of the framework, its implementation architecture, and the planned evaluation methodology.

## II. Thermal Management Framework Design

### *A. Thermal Load Prediction*

The framework begins by forecasting the battery’s thermal load based on the EMS-dispatched power trajectory. The EMS provides a forward-looking charge/discharge plan, which is mapped into heat generation using a simplified electro-thermal model. We consider both irreversible Joule heating (from dynamic internal resistance) and reversible entropic effects, as well as enclosure and ambient heat exchange. The total battery-side thermal power is approximated by Eq. (1):

$$Q_{\text{batt}} = I^2 R_{\text{DCR}} + IT \frac{dU_{\text{OCV}}}{dT} + Q_{\text{env}} + Q_{\text{rad}}, \tag{1}$$

where the first term represents resistive heating, the second captures entropic heat, and the latter terms reflect heat leakage and radiative gain. Resistance and entropic coefficients are derived from cell DCR and open-circuit voltage (OCV) data. This forecasted heat profile allows the controller to anticipate temperature evolution and proactively schedule cooling, especially before EMS-planned high-power events.

### *B. Data-Driven Cooling System Model*

A core component of the framework is a data-driven model of the Liquid Cooling Unit (LCU), built from historical operation data rather than first-principles HVAC modeling. The LCU operates in discrete modes—such as standby, self-circulation, and active cooling—and exposes control inputs including compressor settings and coolant temperature set-points. For control purposes, we model both the **cooling capacity** and **power consumption** of the LCU as nonlinear functions of controllable and environmental variables as shown in Eq. (2):

$$Q_{\text{cool}} = f_1(u, T_{\text{amb}}, Q_{\text{batt}}), P_{\text{LCU}} = f_2(u, T_{\text{amb}}, Q_{\text{batt}}), \tag{2}$$

where $u$ denotes compressor and pump control variables, $T_{\text{amb}}$ is ambient temperature, and $Q_{\text{batt}}$ is the estimated thermal load. These functions are learned from telemetry data using machine learning techniques and capture part-load behavior and nonlinearity that simple COP models may miss. By embedding these models in the optimization loop, the controller can estimate the energy cost of each cooling strategy and select efficient operating points accordingly.

### *C. SOH-Aware Optimization and Control*

With the thermal load forecast and cooling system model in place, the supervisory controller solves an optimization problem over a finite horizon to minimize the combined cost of auxiliary energy use and battery degradation as shown in Eq. (3):

$$\min \sum_{k=1}^{N} (P_{\text{LCU}}(k) + \lambda \cdot \phi(T_{\text{batt}}(k))), \tag{3}$$

where $P_{\text{LCU}}(k)$ is the predicted cooling power at step $k$, and $\phi(T_{\text{batt}}(k))$ is a penalty function that increases with elevated battery temperature. The degradation penalty can be empirically shaped using a convex or exponential model (e.g., $\phi(T) \propto e^{\alpha T}$) to reflect SOH sensitivity. Control decisions include the LCU mode (discrete) and set-point, constrained by battery thermal dynamics and actuator limits. The problem is solved in a rolling horizon fashion, with only the first control action executed each interval. This predictive structure enables early cooling or set-point adjustments based on EMS forecasts and thermal inertia.

### *D. Supervisory Control Structure*

The outcome of the optimization is a supervisory command to the cooling system. We implement a control structure where the **TMS supervisory controller** sits above the local LCU controller (which could be a built-in thermostat or PID loop managing compressor and fan speeds). The supervisory controller’s role is to decide *when* and *how* the cooling system should operate, by selecting the mode and a target temperature. For example, the controller might decide to switch the LCU to Active Cooling Low mode an hour before an anticipated high-power discharge event, setting a target air inlet temperature of 25 °C, to pre-cool the batteries and prevent excessive temperature rise. Once this command is issued, the LCU’s internal control will work to maintain the battery compartment at the set-point. After the heavy discharge, the controller might allow the system to revert to Standby mode to save energy, if temperatures are safely below limits. The supervisory logic also enforces any necessary constraints such as minimum off/on times for the compressor (to avoid short cycling), and coordinates with the EMS and BMS. Coordination means: the EMS provides forecasted power usage and possibly can adjust the plan slightly if thermal constraints are critical; the BMS continuously monitors cell temperatures and provides feedback to the TMS (ensuring that the model predictions remain accurate and that no cell exceeds safe temperature at any time). The entire control loop operates automatically, requiring no manual intervention, and maintains the battery within a predefined optimal temperature band (often around 20–45 °C for Li-ion batteries [1]) under all operating conditions. Figure 1 illustrates the control framework, including the flow of information: EMS forecasts → thermal load predictor → optimization → LCU mode/set-point commands.

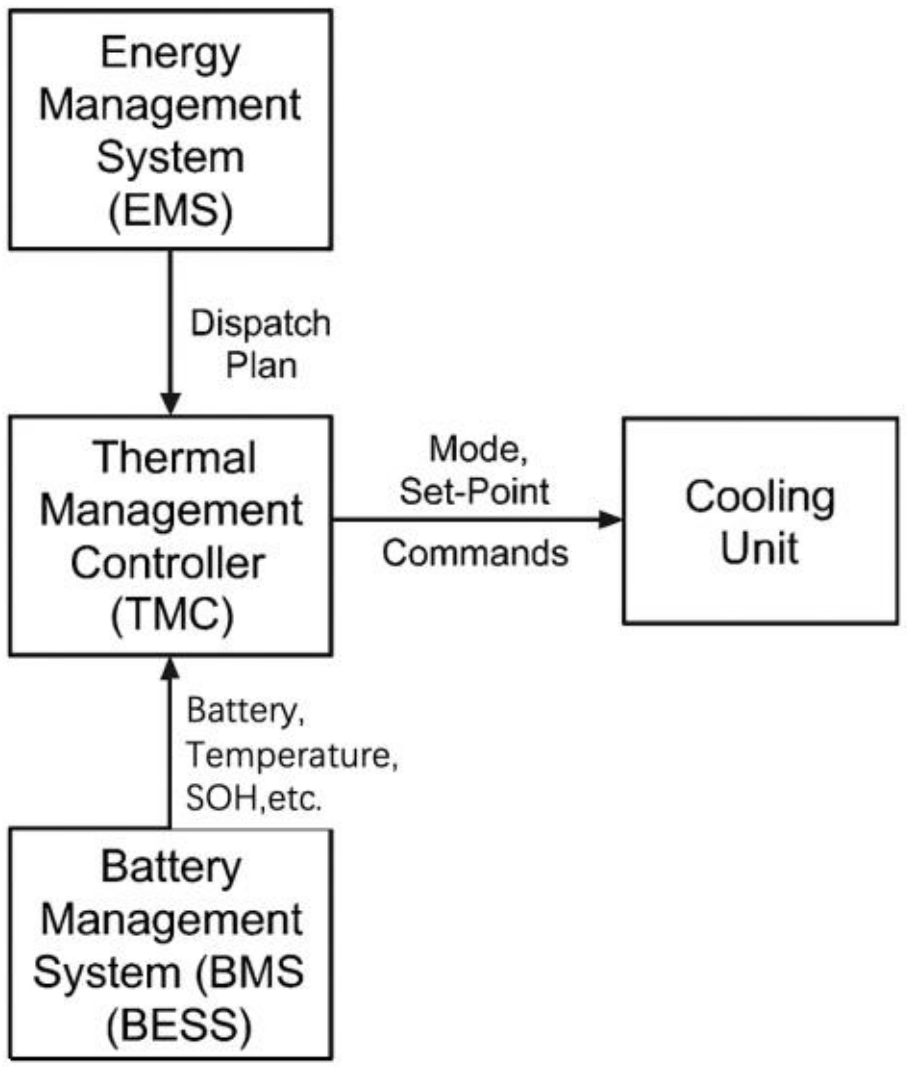

Figure 1. Supervisory control structure for BESS thermal management.

In summary, the proposed framework proactively manages battery temperature by fusing operational planning data with real-time thermal control. This predictive, health-conscious approach is expected to improve both efficiency and battery lifespan compared to traditional thermal management. It is aligned with emerging strategies that integrate battery health awareness into system control.

## III. Implementation Architecture

While the previous section describes the supervisory control logic and decision-making structure, this section details how the proposed framework is deployed on actual BESS hardware and software systems. The implementation focuses on real-time execution, system integration, and robustness requirements rather than control formulation.

• **Energy Management System (EMS):** the EMS runs on the site controller or SCADA layer and provides the day-ahead or hour-ahead dispatch plan (power vs. time). This schedule is transmitted to the Thermal Management Controller (TMC) through a standard communication interface (e.g., Modbus/TCP or OPC UA). In the implementation, the EMS acts purely as a forecasting and scheduling module; it does not execute thermal control itself.

• **Thermal Management Controller (TMC):** the TMC is the central execution engine of the thermal framework and hosts the thermal load predictor, data-driven cooling model, and optimization routine described earlier. Unlike the prior section, which focuses on control logic, here the emphasis is on practical deployment:

– The TMC runs on an industrial PC or PLC to ensure deterministic timing.

– All algorithms are implemented as lightweight modules suitable for execution every 5 minutes, aligned with BESS thermal time constants.

– The TMC exposes a standardized command interface to the LCU (mode + set-point), ensuring compatibility with different vendor cooling systems.

• **Battery Management System (BMS):** the BMS provides the TMC with real-time measurements of cell temperatures, SOC, and SOH indicators. In practice, this communication occurs at 1–5 s intervals. The BMS also handles all safety overrides; if temperatures exceed protection thresholds, the BMS immediately restricts power or commands maximum cooling regardless of TMC decisions. This separation maintains operational safety independent of the optimization layer.

• **Liquid Cooling Unit (LCU) and Local Controller:** the LCU executes the thermal actuation commands provided by the TMC. While the previous section explains the supervisory strategy (mode selection and set-point adjustment), the implementation here emphasizes that the LCU uses its internal PID/thermostat loop to track the target temperature. Communication follows industry protocols, and actuator control (compressor, pump, valves) remains local to the LCU, ensuring stable low-level behavior even if communication delays occur.

• **Data Logging and System Integration:** to support the data-driven cooling model and enable continual improvement, operational data—including LCU power consumption, coolant temperatures, compressor states, and EMS dispatch signals—is logged at high resolution. This data pipeline allows periodic re-identification of the LCU model and provides traceability for system validation and SOH projection.

The overall architecture is modular and designed for drop-in deployment on existing BESS installations. Since the optimization problem is computationally lightweight and the LCU control loop remains local, the system achieves real-time performance without requiring specialized hardware. This separation of supervisory logic and low-level control also ensures safe fallbacks: if the TMC is offline, the LCU defaults to its built-in thermostat mode and the BMS retains ultimate authority over safety.

# IV. Experimental Validation and Results

## *A. Test Procedure and Evaluation Metrics*

To validate the effectiveness of the proposed AI-based thermal control strategy, a series of full-cycle experiments were conducted using a 5.11 MWh containerized liquid-cooled BESS system under a range of ambient temperatures (−30 °C, 25 °C, and 45 °C) and power rates (0.25C and 0.5C). Each test scenario compared the AI controller to a traditional threshold-based control strategy under identical charge/discharge loads.

Each experimental cycle consisted of three distinct stages: (1) charging the battery at the specified C-rate to full state of charge (SOC), (2) immediately discharging back to a low SOC, and (3) maintaining an idle period during which cooling continued until the average battery cell temperature dropped to 28 °C. In the threshold-based baseline, the cooling system activated when the average cell temperature exceeded 34 °C and deactivated below 31 °C. This reactive strategy contrasts with the AI-based approach, which leverages forecasted load and thermal response to dynamically adjust cooling set-points and compressor modes.

The following metrics were used to assess performance:

- **Thermal safety:** Peak and average cell temperatures across all stages must remain within manufacturer limits (typically <45 °C).
- **Cooling efficiency:** Total auxiliary energy consumption (charging, discharging, and rest periods).
- **Post-cycle thermal state:** Residual heat and temperature decay behavior.
- **Responsiveness:** Ability to manage fast transitions (e.g., high-power discharge) without overshoot or undershoot.
- **SOH impact proxy:** Although direct degradation was not observable over short test periods, lower operating temperature was used as a proxy, with extrapolation based on Arrhenius thermal aging models.

The thermal load was emulated using constant-power charge and discharge events at rated conditions. Ambient temperatures were controlled using environmental chambers. Data collected included compressor operation states, coolant temperature, battery cell temperatures, and cooling system power draw. No model recalibration was performed between modes, ensuring a fair comparison.

## *B. Results Analysis*

These results collectively demonstrate the effectiveness and robustness of the proposed AI-based framework across diverse operating conditions.

### *1) Results at 0.25C-rate*

*a) Ambient 25 °C:* the AI controller proactively initiated cooling before temperature thresholds were breached, using EMS forecast data to anticipate heat generation. This allowed gradual activation of the LCU, avoiding compressor overshoot. Compared to threshold control, AI reduced total auxiliary energy from 42.63 kWh to 36.71 kWh (−14%) as shown in Table I. The peak cell temperature was ~2 °C lower, and thermal balance was reached more quickly after discharge. Figure 2 shows cell temperature profiles (orange and purple lines are for the maximum and minimum cell temperatures, respectively).

TABLE I. POWER CONSUMPTION(KWH) IN THE CYCLES

| Mode | Charge | Discharge | Idle | Total energy |
| --- | --- | --- | --- | --- |
| Threshold | 16.16 | 16.99 | 2.5 | 42.63 |
| AI | 15.56 | 15.98 | 2.4 | 36.71 |

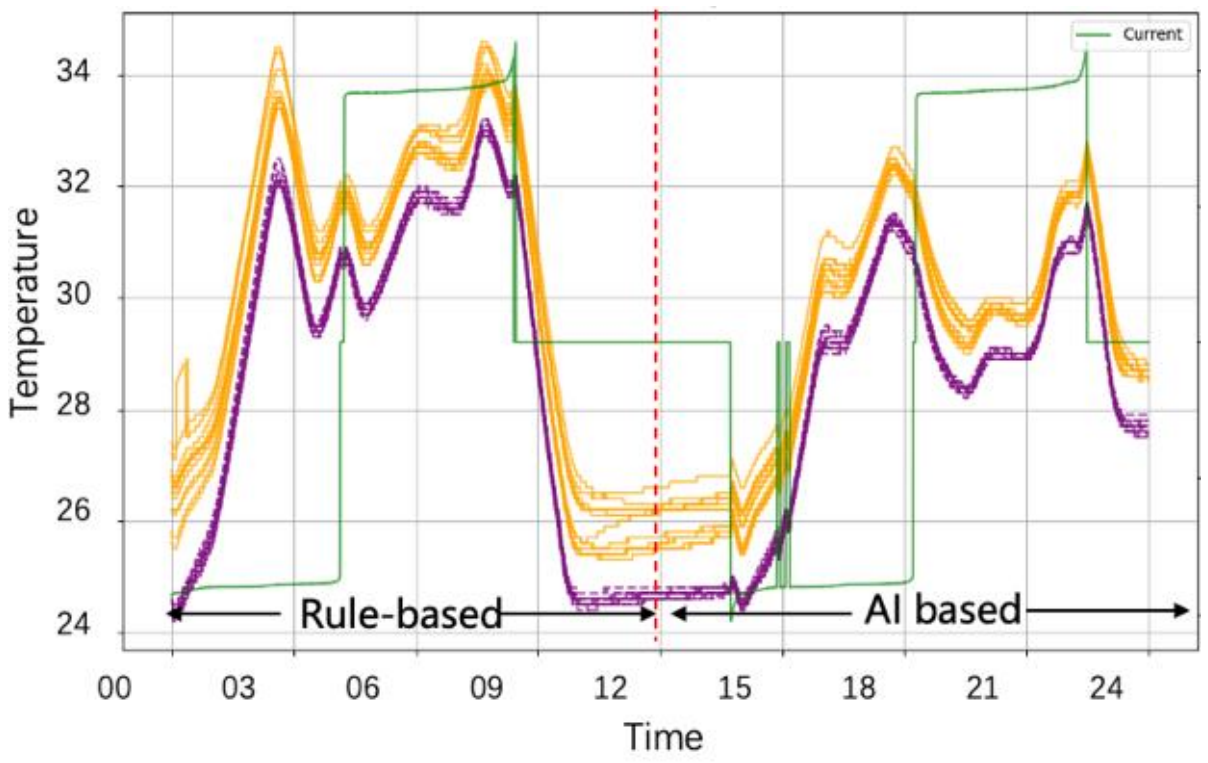

Figure 2. Cell temperature comparison at 25°C (AI vs. threshold control)

*b) Ambient 45 °C:* AI leveraged pre-cooling during charge and increased cooling intensity during discharge to maintain cell temperature under 31 °C. This behavior results from the control algorithm minimizing future SOH penalty by forecasting thermal load peaks and front-loading cooling. While discharge-stage energy consumption was higher, idle-stage cooling demand was drastically reduced. In Table II the total auxiliary energy dropped from 104.41 kWh to 83.96 kWh (−19.6%).

TABLE II. POWER CONSUMTION(KWH) IN THE CYCLES

| Mode | Charge | Discharge | Idle | Total energy |
| --- | --- | --- | --- | --- |
| Threshold | 36.49 | 27.03 | 37.89 | 104.41 |
| AI | 8.548 | 71.5 | 1.89 | 83.96 |

*c) Ambient -30 °C:* the AI algorithm restricted unnecessary compressor operation to avoid triggering low-temperature cutoffs, relying more on internal heat from charging to maintain safe temperature. Energy consumption was comparable between strategies (~14 kWh), but AI produced a ~2 °C cooler pack at rest as presented in Figure 3. This reduction in post-cycle temperature can significantly reduce capacity fade when extrapolated using standard aging models.

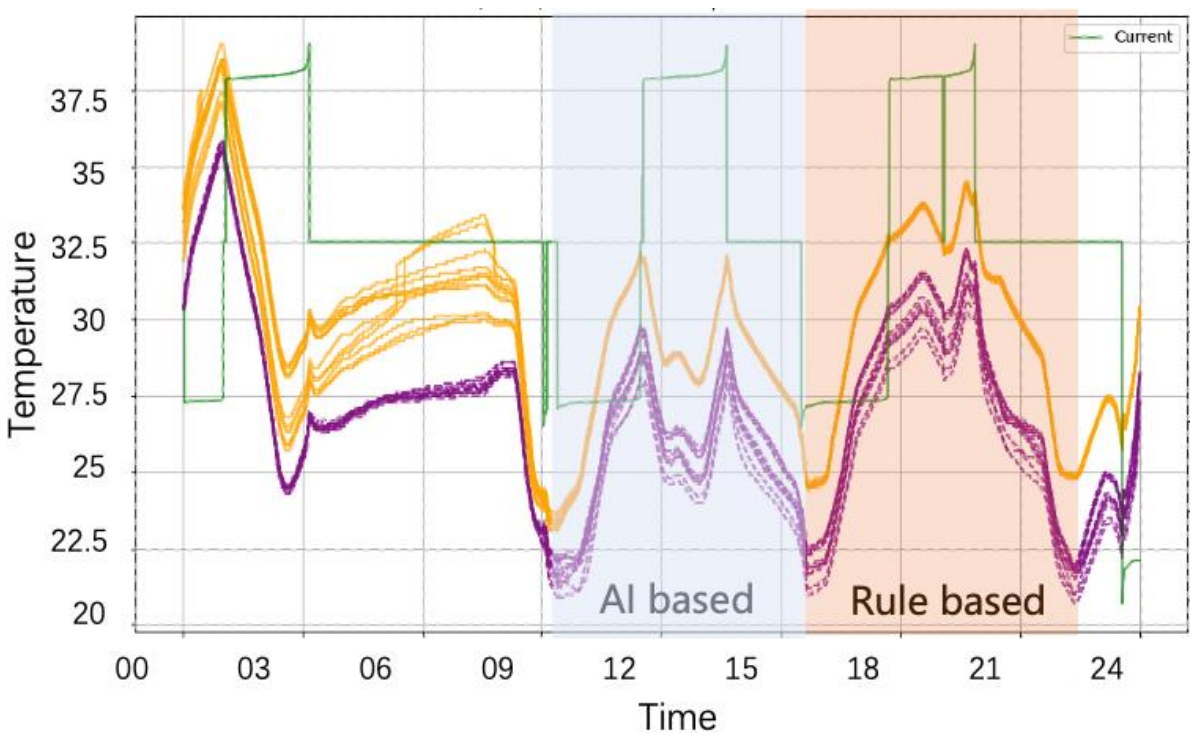

Figure 3. Cell temperature comparison at -30°C (AI vs. threshold control)

### *2) Results at 0.5C-rate*

*a) Ambient 25 °C:* Under higher power stress, the AI controller anticipated aggressive thermal buildup and applied distributed, phase-aware cooling. Instead of reacting post-event, the controller maintained moderate cooling throughout the charge/discharge window. This avoided temperature spikes and overcooling during the rest phase, resulting in energy use of 74.69 kWh vs. 98.98 kWh for the baseline (−24.5%).

*b) Ambient 45 °C:* both AI and threshold controllers operated near cooling hardware saturation. The AI algorithm’s optimization margin was minimal, leading to similar energy and thermal performance (~128 kWh). This confirms the framework’s effectiveness is more pronounced when cooling decisions are not hardware-limited.

*c) Ambient −30 °C:* the AI controller initiated heating-conserving strategies early, including compressor delays and elevated set-point hold, resulting in slightly higher active cooling energy (26.18 kWh vs. 23.11 kWh). However, this tradeoff led to a 3.5 °C lower post-discharge temperature, which translates to measurable SOH benefits over repeated cycles.

### *3) Comparative Summary and Extrapolated SOH Impact*

Table 3 summarizes the measured energy savings across all operating conditions, and the corresponding extrapolated SOH benefits based on empirical thermal-aging models; using Arrhenius-type relationships, a 2–3 °C reduction in average cell temperature during charge/discharge phases can translate into an estimated 20–40% extension in battery life, highlighting the value of tighter thermal control even though direct SOH measurements were not captured during the test window.

TABLE III. Comparative Energy Savings and Extrapolated SOH Benefits of AI-Based Thermal Control Across All Test Conditions

| C-rate | Ambient Temp | Auxiliary Energy | Peak Cell ΔT | End Temp Advantage |
| --- | --- | --- | --- | --- |
| 0.25 | 25 °C | - 14% | ↓ 2 °C | faster cooldown |
| | 45 °C | -19.6% | ↓ 2 -3°C | idle cooling saved |
| | - 30°C | equal | ↓ 2 °C | safer post-cycle |
| 0.5 | 25 °C | -24.5% | similar | idle cooling saved |
| | 45 °C | equal | similar | - |
| | - 30°C | equal | ↓ 3.5°C | faster cooldown |

## V. Conclusions

In conclusion, the proposed predictive thermal management framework represents a significant step towards smarter and more efficient BESS operations. By emphasizing practical design – using available data and forecasts – it sidesteps the need for overly complex or expensive control solutions yet delivers performance improvements that can enhance both the economic and safety aspects of energy storage projects. As BESS deployments continue to grow, such integrated approaches to EMS and thermal control will be increasingly important to ensure these systems operate at peak efficiency with minimal auxiliary losses. We believe this work provides a foundation that industry practitioners and researchers alike can build upon, moving the needle from reactive thermal protection to proactive thermal optimization in battery energy storage systems.